\pdfoutput=1
\documentclass[11pt,a4paper]{article}
\usepackage[T1]{fontenc}
\usepackage{lmodern}
\usepackage[margin=27mm]{geometry}
\usepackage{amsmath,amssymb,amsthm,mathtools}
\usepackage{booktabs,array,tikz}
\usepackage[hidelinks]{hyperref}
\allowdisplaybreaks[1]
\newtheorem{theorem}{Theorem}[section]
\newtheorem{lemma}[theorem]{Lemma}
\newtheorem{proposition}[theorem]{Proposition}

\theoremstyle{definition}
\newtheorem{definition}[theorem]{Definition}

\newcommand{\bit}{\{0,1\}}
\newcommand{\ind}{\mathbf 1}
\newcommand{\Id}{\mathcal I}
\newcommand{\Cnt}{\mathcal D_m}
\newcommand{\Clk}{\mathcal P_m}
\DeclareMathOperator{\ord}{ord}

\newcommand{\mainarxiv}{2612.32157}

\title{Exact Universality of Symmetric Ternary Boolean Rules on Cubic Graphs}
\author{Roberto Casadei\thanks{Department of Computer Science and Engineering,
University of Bologna, Cesena, Italy.}\and
Niccol\`o Castronuovo\footnotemark[1]\and
Alberto Dennunzio\thanks{Department of Informatics, Systems and Communication,
University of Milano-Bicocca, Milan, Italy.}\and
Luciano Margara\footnotemark[1]}
\date{}

\begin{document}
\maketitle

\begin{abstract}
We classify all sixteen symmetric Boolean rules of three inputs according
to their ability to realize finite deterministic dynamical systems
exactly on simple connected cubic graphs. For a fixed rule, exact universality
requires that for every $m$ a single graph, chosen independently of
the target, contain every system on at most $m$ states as an invariant
subsystem, with one network update per target transition.
A rule is exactly universal if and only if its weight-indexed truth
table changes value at least twice.
Among the universal rules, precisely the six rules with two changes
attain the optimal space order $\Theta((\log m)^2)$, which is also
forced for unrestricted Boolean maps.
The remaining two universal rules, XOR and XNOR, require
$\Omega(m^{3/2}/\log m)$ vertices, and we give a common host
on $O(m^2/\log m)$ vertices.
This extends the Exactly-One theorem established in our companion
paper. The nonlinear constructions rely on compatible pulse histories
and programmable clocks; for Exactly-Two they use finite certificates
of local update identities, which are checked by short programs
supplied with the paper.
\end{abstract}


\section{Introduction}

How much does a local rule determine the dynamical capabilities of a
network, when its interaction graph is allowed to vary?
For a finite deterministic system, encoding the states by binary
configurations is straightforward if the global transition map is
unrestricted and may depend on the target. A different question
arises when the local rule is fixed, the interaction graph is
undirected and of constant degree, and the same graph must accommodate
every target of a given maximum size. In this setting, the rule
and graph together define a single finite dynamical system from
which all the targets must be recovered by their choice of invariant
subsets.

In our companion paper~\cite[Theorem~1.2]{CDM2026EO} we prove that
the Exactly-One rule, which
activates a vertex precisely when one of its three neighbours is
active, admits such universal hosts on cubic graphs with
$O((\log m)^2)$ vertices. This is optimal, up to multiplicative
constants, even if arbitrary global maps on binary configuration
spaces are allowed. The present paper determines the answer for
every other symmetric ternary Boolean rule. It takes the
Exactly-One theorem and the general functional-graph reduction
of \cite{CDM2026EO} as established results.

There are two important differences between exact universality and
the usual simulation of a Boolean computation. First, the
simulation must preserve individual transitions rather than only
the configurations observed at certain times. Second, the host
depends on the bound $m$, not on the transition table of the
target. In particular, realizing an arbitrary Boolean circuit
after several iterations need not yield an exact universal host.
Earlier results on totalistic networks show the richness of isolated
and interval rules in implementing Boolean functions
\cite{GAMRW2021}. Intrinsic simulation and its construction by
compatible local histories are developed in
\cite{RiosWilsonTheyssier2024I,RiosWilsonTheyssier2024II}.
Our objective is specifically the classification for a common host
under the one-step embedding requirement.

The classification reveals a distinction between the nonlinear and
affine universal rules. The two affine rules cannot pack all
possible periods into a polylogarithmic number of vertices:
cycles of different odd prime lengths force different irreducible
factors in a characteristic polynomial. By contrast, the nonlinear
Exactly-Two and Not-All-Equal rules admit compact programmable
periods. In the latter case, a basic pulse interface has duration
three, so obtaining periods not divisible by three requires a
further construction. We obtain them by arranging three compatible,
appropriately shifted pulse schedules in a single circuit.

Section~\ref{sec:prelim} states the classification and specifies
the results used from the companion paper. Sections~\ref{sec:threshold}
and~\ref{sec:affine} deal with threshold and affine rules.
Section~\ref{sec:pulses} establishes the common nonlinear interface;
Sections~\ref{sec:other-count}--\ref{sec:nae-periods} use it to
obtain compact transients and arbitrary exact periods.
Section~\ref{sec:assembly} completes the classification.
The finite Exactly-Two certificates and their use are explained in
Appendix~\ref{app:e2}; the small Not-All-Equal gadgets and cubic
completion are given in Appendix~\ref{app:nae}.

\subsection{Computer-assisted verification}

Except for the finite Exactly-Two gadget certificates, the results
are established by mathematical arguments not requiring computational
verification. The certificate validity conditions are exhaustive
tests of small Boolean truth tables and integer incidence counts.
All certificate data, their full printed representation, and
independently written verification programs are provided as
ancillary files of the arXiv version of this paper
(Appendix~\ref{app:e2}).
Their verification is part of the proof for Exactly-Two; supplementary
finite experiments on other constructions are not needed for the
theorems. No full configuration-space enumeration is required.

\section{Preliminaries and statement of the classification}
\label{sec:prelim}

Throughout, $\log=\log_2$ and $m\geq2$. All graphs used as hosts are
finite, simple, connected, undirected and cubic. We shall also use
intermediate graphs that are disjoint unions or have missing
incidences, specifying the way these are completed.

\begin{definition}[Symmetric rules and network dynamics]
A symmetric ternary Boolean rule is specified by its four-bit truth
table $f=f_0f_1f_2f_3$, where $f_j$ is its value on inputs of
Hamming weight $j$. For a cubic graph $G=(V,E)$ let
$F_{f,G}:\bit^V\to\bit^V$ be the synchronous update
\[
  (F_{f,G}(x))_v=f_{\sum_{u\in N_G(v)}x_u}.
\]
In particular, the state of $v$ itself is not an input. Write
\[
  c(f)=\sum_{j=0}^{2}\ind\{f_j\ne f_{j+1}\}
\]
for the number of changes in the truth table.
\end{definition}

\begin{definition}[Exact universality and space cost]
A finite system $(X,T)$, with $T:X\to X$, embeds exactly in
$(Y,U)$ if there is an injective map $\varphi:X\to Y$ such that
$U\circ\varphi=\varphi\circ T$.
A host is $m$-universal if it admits such an embedding for every
nonempty target of at most $m$ states. For a fixed rule $f$ put
\[
 n_f(m)=\min\{|V(G)|: (\bit^{V(G)},F_{f,G})
                         \text{ is }m\text{-universal}\},
\]
with $\min\varnothing=+\infty$.
We call $f$ exactly universal if $n_f(m)<\infty$ for every $m$,
and space-optimal if $n_f(m)=\Theta((\log m)^2)$.
\end{definition}

Exact embeddings preserve transient lengths, least periods and
all forward coalescences. They need not preserve Hamming distances,
nor be disjoint for different targets. We denote the representatives
\[
 E_1=0100,\qquad E_2=0010,\qquad N=0110,\qquad P=0101,
\]
corresponding respectively to Exactly-One, Exactly-Two, Not-All-Equal
and parity (XOR).

\begin{theorem}[Complete classification]\label{th:classification}
For any symmetric ternary Boolean rule $f$ on simple connected
cubic graphs:
\begin{enumerate}
\item $f$ is exactly universal if and only if $c(f)\geq2$.
\item It is space-optimal if and only if $c(f)=2$.
\item If $c(f)=3$, then $f$ is XOR or XNOR, and
\[
 n_f(m)=\Omega\bigl(m^{3/2}/\log m\bigr),
 \qquad
 n_f(m)=O\bigl(m^2/\log m\bigr).
\]
\end{enumerate}
If $c(f)\leq1$, no host is $m$-universal for $m\geq3$.
\end{theorem}

Table~\ref{tab:classification} gives the individual truth tables.
The asymptotic gap for the affine rules is not closed here.

\begin{table}[htbp]
\centering\small
\begin{tabular}{@{}llcl@{}}
\toprule
Rules & Family & $c(f)$ & Universal space cost\\
\midrule
$0000,\ 1111$ & Constant & 0 & $\infty$ for $m\geq2$\\
$0001,\ 0011,\ 0111$ & Increasing threshold & 1 & $\infty$ for $m\geq3$\\
$1000,\ 1100,\ 1110$ & Decreasing threshold & 1 & $\infty$ for $m\geq3$\\
$0100,\ 1101$ & Exactly-One and dual & 2 & $\Theta((\log m)^2)$\\
$0010,\ 1011$ & Exactly-Two and dual & 2 & $\Theta((\log m)^2)$\\
$0110,\ 1001$ & Not-All-Equal and dual & 2 & $\Theta((\log m)^2)$\\
$0101,\ 1010$ & XOR, XNOR & 3 & $\Omega(m^{3/2}/\log m)$, $O(m^2/\log m)$\\
\bottomrule
\end{tabular}
\caption{The sixteen rules, with truth tables indexed by input weight
from zero to three. Bounds on universal hosts are asymptotic in $m$.}
\label{tab:classification}
\end{table}

\subsection{The common reduction}

We use two rule-independent results from \cite{CDM2026EO}, stated
here to make precise which dynamical capabilities suffice for a graph
construction. Let $k=\lceil\log(m+1)\rceil$. Define the following
abstract systems:
\begin{itemize}
\item $\Id$: the identity on two states (a fixed bit);
\item $\Cnt$: the countdown on $\{0,\ldots,m\}$ with successor
$t\mapsto\max(t-1,0)$;
\item $\Clk$: a disjoint union of one cycle of each period $1,\ldots,m$.
\end{itemize}

\begin{lemma}[Product representation]\label{lem:product}
The exact synchronous product
\[
          \Id^k\times\Cnt^{1+k}\times\Clk
\]
is $m$-universal.
\end{lemma}
\begin{proof}
Put $k_0=\lceil\log m\rceil\leq k$ and $M_j=\lfloor(m-1)/2^j\rfloor$.
By~\cite[Lemma~3.2]{CDM2026EO}, every system with at most $m$ states
embeds exactly in
\[
   \Id^{k_0}\times\mathcal D^{(m-1)}\times
   \prod_{j=0}^{k_0-1}\mathcal D^{(M_j)}\times\Clk,
\]
where $\mathcal D^{(M)}$ denotes the countdown on $\{0,\ldots,M\}$;
the clock of~\cite{CDM2026EO} is $\Clk$. For $M\leq m$, the set
$\{0,\ldots,M\}$ is forward invariant in $\Cnt$, and $\Cnt$ restricted
to it is $\mathcal D^{(M)}$. Hold the remaining $k-k_0$ fixed bits and
$k-k_0$ countdowns at the fixed state zero. A product of exact
embeddings is an exact embedding.
\end{proof}

A countdown is realized by the last $m+1$ consecutive states of
any transient of length at least $m$ ending at a fixed point.
A clock is realized by selecting one orbit of every required
least period; orbits with distinct least periods do not intersect.
Disjoint unions of graph modules realize independent synchronous
products. Thus the product lemma reduces our problem to constructing
these factors and joining them without altering any of their
one-step transitions.

\begin{proposition}[Rule-independent lower bound]
\label{prop:lower}
If an arbitrary map on $n$ binary variables is $m$-universal,
then
\[
 n\geq \tfrac12 b^2-b\log b-O(b),\qquad b=\log m.
\]
In particular, $n_f(m)=\Omega((\log m)^2)$ for every exactly
universal rule.
\end{proposition}

This is \cite[Theorem~1.1 and Proposition~2.2]{CDM2026EO}.
The lower bound follows from universal-tree estimates
\cite{CCG}, by considering the rooted-tree targets that must
occur in fixed-point basins. We use it only in its asymptotic
form. The Exactly-One theorem \cite[Theorem~1.2]{CDM2026EO} already proves
$n_{E_1}(m)=\Theta((\log m)^2)$; no part of its graph construction
will be repeated here.

\section{Threshold rules and duality}\label{sec:threshold}

\begin{lemma}[Exclusion of threshold rules]
If \(c(f)\leq1\), every periodic orbit on an undirected cubic graph
has least period at most two. In particular \(n_f(m)=\infty\)
for \(m\geq3\).
\end{lemma}
\begin{proof}
Such rules are constants or increasing/decreasing thresholds.
For nonconstant thresholds the local map can be written
\[
  F(x)_i=\ind\{(Wx)_i>\theta\},
\]
where \(W\) is the adjacency matrix or its negative, and
\(\theta\) is a half-integer. Thus \(W\) is symmetric. The
classical period-two theorem for synchronous symmetric threshold
networks \cite{GolesOlivos1980} applies; constant rules trivially
have only one periodic state. A three-cycle cannot embed exactly;
for constant rules even the identity on two states cannot embed.
\end{proof}

Define \(f^*_j=1-f_{3-j}\). The global bit complementation
\(C(x)_v=1-x_v\) satisfies \(C F_{f,G} C=F_{f^*,G}\) on every
cubic graph, so \(n_f(m)=n_{f^*}(m)\). The six rules with
two changes comprise the three pairs represented by \(E_1,E_2,N\).
The main theorem of \cite{CDM2026EO} settles \(E_1\), and hence its dual. It remains to
treat the two affine rules and the representatives \(E_2,N\).

\section{Affine universality and its space cost}\label{sec:affine}

For XOR, \(F_{f,G}(x)=Ax\) over \(\mathbb F_2\), with \(A\)
the adjacency matrix of \(G\). For XNOR it is \(Ax+\mathbf 1\).
We first describe a shift register that will also be useful for
Exactly-Two.

\begin{lemma}[Cubic shift register]\label{lem:shift}
For every \(n\geq3\) there is one connected cubic graph on \(6n\)
vertices whose XOR dynamics and Exactly-Two dynamics each contain
the \(n\)-bit cyclic shift as an invariant subsystem (with different
encodings). The graph has an edge whose states are permanently
\(00\) in the XOR encoding and \(11\) in the Exactly-Two encoding.
\end{lemma}
\begin{proof}
For each \(i\in\mathbb Z/n\mathbb Z\), take six vertices
\(u_i,v_i,p_i,q_i,c_i,d_i\). Join the \(u_i\)'s in a cycle
and the \(v_i\)'s in a cycle. Within each position add edges
\[
 u_ip_i,\ v_iq_i,\ p_ic_i,\ p_id_i,\ q_ic_i,\ q_id_i,\ c_id_i.
\]
Every vertex has degree three, and the graph is simple and connected.
Figure~\ref{fig:shift-cell} displays a single cell and its connections
to the neighbouring cells. The following encodings implement
\(x'_i=x_{i-1}\).

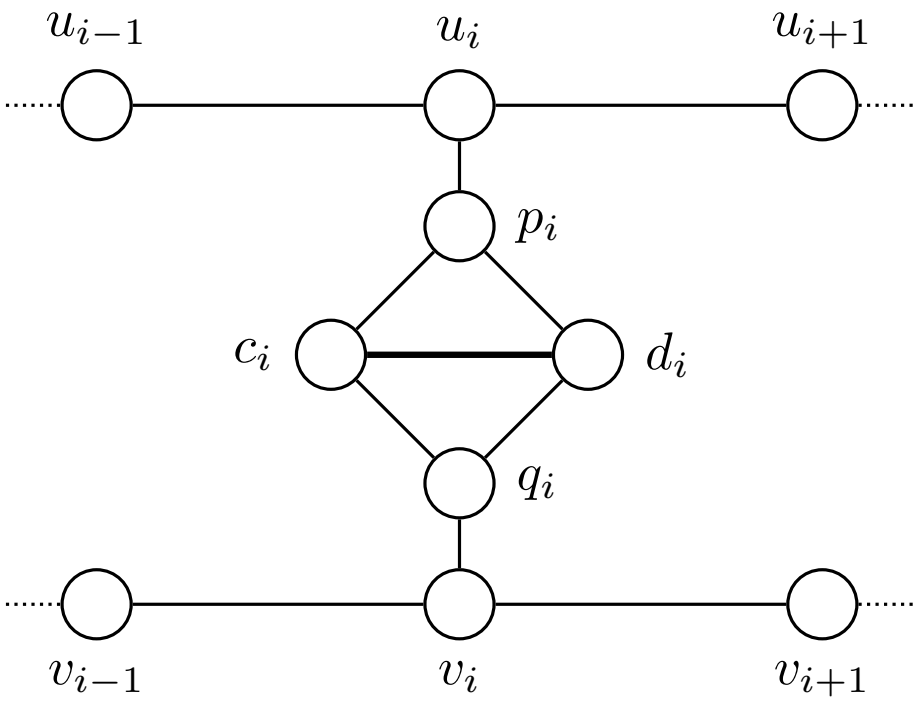
\begin{figure}[htbp]
\centering
\begin{tikzpicture}[vertex/.style={circle,draw,inner sep=0pt,minimum size=13pt},
                     every label/.style={font=\small},line width=.6pt]
\node[vertex,label=above:$u_{i-1}$] (ul) at (-2.4,1.65) {};
\node[vertex,label=above:$u_i$] (u) at (0,1.65) {};
\node[vertex,label=above:$u_{i+1}$] (ur) at (2.4,1.65) {};
\node[vertex,label=below:$v_{i-1}$] (vl) at (-2.4,-1.65) {};
\node[vertex,label=below:$v_i$] (v) at (0,-1.65) {};
\node[vertex,label=below:$v_{i+1}$] (vr) at (2.4,-1.65) {};
\node[vertex,label=right:$p_i$] (p) at (0,.85) {};
\node[vertex,label=right:$q_i$] (q) at (0,-.85) {};
\node[vertex,label=left:$c_i$] (c) at (-.85,0) {};
\node[vertex,label=right:$d_i$] (d) at (.85,0) {};
\draw (ul)--(u)--(ur) (vl)--(v)--(vr);
\draw (u)--(p) (v)--(q) (p)--(c) (p)--(d) (q)--(c) (q)--(d);
\draw[very thick] (c)--(d);
\draw[densely dotted] (-3,1.65)--(ul) (ur)--(3,1.65)
                         (-3,-1.65)--(vl) (vr)--(3,-1.65);
\end{tikzpicture}
\caption{A cell of the cubic shift register. The thick edge
$c_i d_i$ is permanently $00$ for XOR and $11$ for Exactly-Two.
The other cells have the same internal structure; the $u$- and
$v$-rails close cyclically.}
\label{fig:shift-cell}
\end{figure}
\[
\begin{array}{c|cccccc}
 &u_i&v_i&p_i&q_i&c_i&d_i\\\hline
 \text{XOR}&x_i&x_i&x_{i+1}&x_{i+1}&0&0\\
 E_2&x_i&1-x_i&1-x_{i+1}&x_{i+1}&1&1
\end{array}
\]
For XOR, the two equal contributions \(x_{i+1}\) cancel
in each cycle-vertex update. The output of \(p_i\) or \(q_i\)
is \(x_i=x'_{i+1}\); the auxiliary vertices see two equal
bits and a zero and remain zero.
For \(E_2\), \(u_i\) sees \(x_{i-1},x_{i+1},1-x_{i+1}\),
so its next value is \(x_{i-1}\). The same calculation with
complements yields \(1-x_{i-1}\) for \(v_i\).
The two auxiliary ones cause the next states of \(p_i,q_i\)
to be \(1-x_i,x_i\). Finally \(c_i,d_i\) each see one active
among \(p_i,q_i\) and the other auxiliary one, so remain one.
These equations give the claimed encodings, and \(c_id_i\)
is the specified permanent edge.
\end{proof}

\begin{lemma}[Connecting permanent-edge modules]\label{lem:permanent}
Let finitely many disjoint connected cubic graphs each have
a distinguished edge whose endpoints are always both \(\beta\)
on the subsystem of interest. For XOR take \(\beta=0\); for \(E_2\)
take \(\beta=1\). Their product subsystem embeds in one connected
cubic graph with four additional vertices per component.
\end{lemma}
\begin{proof}
Index the modules by \(i\) cyclically.
Replace the permanent edge of module \(i\) by a path with
three new internal vertices \(a_i,b_i,h_i\), all held at the
permanent value \(\beta\). Introduce \(z_i\) with edges to
\(a_i,b_i,h_{i+1}\), and prescribe state zero at \(z_i\).
All old endpoint neighbourhoods retain their original multiset
of states. Each new path vertex sees \(\beta,\beta,0\), which updates
to \(\beta\) under the corresponding rule. Each \(z_i\) sees
\(\beta,\beta,\beta\), which updates to zero in both cases. This verifies
the invariant encoding on the whole product. All degrees are
three, the added connections join the modules, and all edges
are between distinct vertices with no repetitions (also for
one module).
\end{proof}

\begin{lemma}[XOR countdowns]\label{lem:affine-count}
There are connected cubic XOR modules of order \(O(m)\)
containing a countdown of length \(m\) and a permanent
\(00\) edge.
\end{lemma}
\begin{proof}
Let \(n\) be the smallest power of two at least \(2m\),
so \(n\geq4\). On a cycle of length \(n\), the XOR update is
\(B=S+S^{-1}=S^{-1}(I+S)^2\), where \(S\) is the cyclic shift.
Since \(S^n=I\) and the characteristic is two,
\(B^{n/2}=0\). On the unit vector \(e_0\),
\[
 B^{n/2-1}e_0=S^{1-n/2}(I+S)^{n-2}e_0\ne0:
\]
the exponents \(0,\ldots,n-2\) give distinct cyclic positions
and the constant term is one. Thus this trajectory first
reaches zero at time \(n/2\geq m\), and its final \(m+1\) states
give a countdown. Take two copies of the cycle. For each
position \(i\) add a new vertex \(z_i\), prescribed state zero,
adjacent to the two copies of vertex \(i\), and pair the \(n\)
new vertices \(z_i\) by a perfect matching. This is connected,
cubic, and preserves the encoded states: each cycle vertex sees
its two cycle neighbours and a zero, and each \(z_i\) sees two
equal bits and a zero. The matching
edges are permanently \(00\).
\end{proof}

\begin{proposition}[Affine upper bound]\label{prop:affine-upper}
For XOR and XNOR, \(n_f(m)=O(m^2/\log m)\).
\end{proposition}
\begin{proof}
Use \(k\) fixed-bit shift registers of length three and
\(1+k\) countdown modules from Lemma~\ref{lem:affine-count}.
For every prime \(p\leq m\), let \(P_p\) be the largest power
of \(p\) at most \(m\). Use one cubic shift module of length
\(P_p\), except use length four when \(P_p=2\).
Each such shift has configurations of every least
period dividing \(P_p\) (also when the shift has length four and \(P_p=2\)): repeat a length-\(p^a\) word with
one active bit, and use the zero word for period one.
For any \(L=\prod_p p^{a_p}\leq m\), select such configurations
in all modules. Their product has least period exactly \(L\),
the least common multiple of the component periods.
The period-one choice is fixed. A shift of length three has
the two constant words to store an invariant bit.
Lemma~\ref{lem:permanent} joins all modules with linear overhead.
Lemma~\ref{lem:product} gives universal exact embeddings, at cost
\[
 O\left(m\log m+\sum_{p\leq m} P_p\right)
 \leq O(m\log m+m\pi(m))=O(m^2/\log m).
\]
Here \(\pi(m)=O(m/\log m)\) is the classical prime-counting bound
\cite{HardyWright}.
For XNOR, a translation conjugates its affine map to XOR
on the \emph{same} graph. Indeed, if \(w\in\ker(I+A)\),
then in characteristic two, by symmetry and zero diagonal,
\[
 0=w^{\mathsf T}(I+A)w=w^{\mathsf T}\mathbf1 .
\]
Thus \(\mathbf1\in\ker(I+A)^\perp=\operatorname{im}(I+A)\).
Choose \(c\) with \((I+A)c=\mathbf1\).
The change of coordinates \(x\mapsto x+c\) conjugates
\(x\mapsto Ax\) to \(x\mapsto Ax+\mathbf1\), proving the claim.
\end{proof}

\begin{proposition}[Affine lower bound]\label{prop:affine-lower}
For XOR and XNOR,
\[
 n_f(m)\ \geq\ \sum_{2<p\leq m}\ord_p(2),
 \qquad
 \sum_{2<p\leq m}\ord_p(2)=\Omega(m^{3/2}/\log m),
\]
where the sum is over odd primes and \(\ord_p(2)\)
is the multiplicative order of \(2\bmod p\).
In addition a transient of length \(m-1\) alone requires
at least \(m-1\) bits.
\end{proposition}
\begin{proof}
By the translation above, consider the linear map \(A\) on
\(n\) bits. Its images stabilize within \(n\) steps and the
restriction to the stable image is invertible. Hence its
transient lengths are at most \(n\).

If some \(x\) has least period an odd prime \(p\), the minimal
polynomial of \(x\) under \(A\) divides \(t^p-1\) and does not
divide \(t-1\). The polynomial \(t^p-1\) is separable in
characteristic two, and every irreducible factor other than
\(t-1\) has degree \(\ord_p(2)\), since the
Frobenius orbit of a primitive \(p\)-th root has that length.
The vector minimal polynomial divides the characteristic
polynomial of \(A\). Distinct primes impose distinct, hence coprime,
irreducible factors:
their nontrivial roots have different orders. Because a common
host contains the \(p\)-cycle for every \(p\leq m\), summing
the degrees gives the bound.

The classical estimates
\(\pi(m)=\Theta(m/\log m)\) and
\(\sum_{p\leq m}\log p=\Theta(m)\)
\cite{HardyWright} imply
\[
  \sum_{\sqrt m<p\leq m}\log p=\Omega(m).
\]
Every prime of multiplicative order at most \(H\) divides
\(\prod_{i=1}^H(2^i-1)\), a number of logarithm \(O(H^2)\).
Take \(H=\lfloor\varepsilon\sqrt m\rfloor\) with a sufficiently
small absolute \(\varepsilon>0\). The sum of logarithms of
the remaining primes in \((\sqrt m,m]\) is \(\Omega(m)\),
so there are \(\Omega(m/\log m)\) such primes. Each contributes
more than \(H\) to the order sum, proving the estimate.
\end{proof}

\section{Compatible pulse interfaces}\label{sec:pulses}

Exactly-Two and Not-All-Equal require a different local interface
from the one used for Exactly-One in \cite{CDM2026EO}.
The two constructions are specified in
Appendices~\ref{app:e2} and \ref{app:nae}.
The following form of compatible-trajectory composition is
a specialization of the glueing principle of
\cite{RiosWilsonTheyssier2024II}.

A module has private vertices, prescribed resting states, and
designated ports. Each port has one external edge location;
all other missing incidences, if any, are occupied by fixed
support bits specified by the rule. A pulse of logical value
\(x\) at time \(t\) changes a designated port's resting value
by XOR with \(x\), for that instant only. A pulse of value zero
is simply the absence of a change at the scheduled time. A logical
port may consist of a fixed-size bundle of physical ports carrying
the same bit.
A pulse sent at time \(t\) is received at \(t+1\); the sender
must tolerate that receiving neighbour's reciprocal pulse.
Each module specifies the full private configuration during
a finite operation, including the reciprocal effects through
all ports. The all-absent input leaves the module resting.
We call the time from the scheduled incoming external pulse
to the scheduled outgoing pulse the delay, even when the value
of a pulse is zero.

\begin{lemma}[Pulse composition]\label{lem:pulse-compose}
Connect output ports to input ports with the prescribed resting
state at each endpoint (not necessarily equal across the edge)
and matching prescribed signals at both ends.
Suppose that each module satisfies its local update equations on
each operation window and at rest. Successive windows of a given
module have disjoint interiors and can meet only at a common
resting configuration. Outside them the module is at rest.
Then the prescribed private histories form a trajectory of the
undirected global dynamics, including at the reciprocal port
edges. This also holds for a bi-infinite periodic schedule.
\end{lemma}
\begin{proof}
For every private vertex and time, its local neighbourhood either
has its resting values or is one of the checked local histories.
The only neighbours outside the module are fixed supports or
ports of adjacent modules; by compatibility these have exactly
the values used in the local check. The resting histories also
satisfy the local update, and the windows include the boundary
updates back to rest. Thus every one-step local equation holds
simultaneously. Determinism proves the forward trajectory assertion,
and a bi-infinite compatible history gives an orbit by choosing
its state at time zero. No independence of adjacent modules is
assumed beyond the checked interface. At a shared boundary the
last update of the earlier window produces the resting state,
and the next update uses the new external input. Every reciprocal
pulse is accounted for even though the logical circuit is directed.
\end{proof}

Appendix~\ref{app:e2} establishes the following finite facts for
\(E_2\): compatible pulse copy, duplication, AND and OR,
at a common fixed delay after padding, and width-preserving
copy paths whose delays can be any sufficiently large
integer. The modules are entirely cubic after wiring;
connections to permanent \(11\) edges permit connectedness by
Lemma~\ref{lem:permanent}. The primitive Exactly-Two certificates
are data, and their validity is verified by exhaustive local
integer identities, not random trajectories. Their large
constant sizes are not estimates of graph sizes practical at
small \(m\).

Appendix~\ref{app:nae} gives small explicit Not-All-Equal pulse
copy, duplication, AND and OR modules, all of delay three,
together with a connected cubic realization of their fixed
support bits. We next show how these interfaces imply the
required compact countdown and clock. This is the part of
the argument shared by the two rules.

\section{Compact countdowns for both nonlinear rules}\label{sec:other-count}

Use dual-rail pulse signals. A present bit \(b\) is represented
by \((b^+,b^-)=(b,1-b)\); an absent bit is \((0,0)\).
NOT swaps rails, AND on present data computes
\((a^+\land b^+,a^-\lor b^-)\), and OR is dual.
Any fixed Boolean computation on present inputs can be so
implemented with the pulse gates, while all-absent inputs
produce no pulses. Unary copies and duplicators align all
outputs; logical fan-in and fan-out remain bounded.
For circuits of increasing size, we use the elementary
layout principle of \cite[Section~5.1]{CDM2026EO}: arrange Boolean operations
in layers, use copy trees for fan-out, and retain signals by
copies in the intervening layers. Thus a constant number
of layers of width $O(k)$ and bounded fan-out costs $O(k)$
vertices. With $O(\log(k+1))$ such layers the size is
$O(k\log(k+1))$, and the physical delay is $O(\log(k+1))$.
When a constant is needed in a Boolean circuit, its dual-rail
representation is generated from a present marker: that marker is
the one rail, and a conjunction of complementary rails supplies the
zero rail. The marker is duplicated by a copy tree. No constant-one
pulse is generated when the input word is absent.
Each macro operation has fixed finite cost. All ordinary gates
are assigned the same delay for a given rule, and every layer
consists of such gates.

For a countdown, use \(k\) stages containing presence bits
\(a_i\) and dual-rail data \(b_i,c_i\) for \(0\leq i<k\).
The absence convention is that all rails of an absent
stage are zero. Initialize all stages present, all \(b_i=0\),
\(c_0=1\), and \(c_i=0\) for \(i>0\).
Compute \(d_i=b_i\land c_i\) on two rails, and set
\[
 e_0=a_0\land d_{k-1}^-,\qquad
 e_i=a_i\land a_{i-1}\quad(1\leq i<k).
\]
Use \(e_i\) as the new presence bit, mask \emph{both} output rails
of each new data value by \(e_i\), and, for enabled stages,
compute
\[
 b_i'=b_i\oplus c_i,\qquad c'_0=1,\qquad c'_i=d_{i-1}\ (i>0).
\]
For the constant carry \(c'_0\), the actual two rails are
\((e_0,0)\), with a zero obtained from the AND of complementary
old rails. If \(e_i=1\) then all the operands used at stage
\(i\) are present (for \(i>0\), both it and its predecessor
are present); if \(e_i=0\) its output rails are zero. Thus
the representation is preserved, including during shutdown.
The next presence bits depend only on old bits, and once
zero they remain zero.

While all stages are enabled, the data and carry bits obey the
half-adder recurrence of~\cite[Remark~9.4]{CDM2026EO}. Here $d_i$
is the carry \emph{before} the one-round delay to the next stage.
With the enables held high, let $T_i(h)$ be the round of the $h$-th
occurrence of $d_i=1$, starting at round zero. The low bit toggles
every round, so $T_0(h)=2h-1$. Each higher stage produces a carry
on every second incoming carry, giving $T_i(h)=T_{i-1}(2h)+1$
for $i>0$. Hence $T_i(h)=2^{i+1}h+i-1$. The first top carry therefore occurs at
round $2^k+k-2$. It disables stage zero at the next round.
Absence then propagates one stage per round, so after round
$2^k+2k-2$ all stages are absent. At most a fixed number of further physical steps
are needed for the final operation windows to finish.
Each stage has a constant number of gates and uses each
signal a bounded number of times, so the layered pulse
implementation has \(O(k)\) vertices and constant round delay.

For precision about initialization, terminate each feedback
wire by a pulse copy, with equal output times.
Choose time zero to be the instant at which those copies
emit the initial register word. Initialize their private
states from their checked pulse histories for the required
output bits; all other modules are at rest. For $E_2$ the terminal copy on each rail is the final array of W5
primitives. At emission its receiving ports have already
returned to rest, as have those of the corresponding copy for $N$.
Thus the upstream modules may start at rest. The downstream
receiving ports respond at time one.
The part of the terminal-copy history after the emission,
including the reciprocal pulse, is consistent with the new
round. This is a legitimate starting configuration; no
initialization by external input during the forward trajectory
is involved. If necessary insert common extra copies in the
return path to ensure successive operation windows at each
module are disjoint. They add constant depth per round.

By Lemma~\ref{lem:pulse-compose} the prescribed sequence
is the actual forward trajectory. It remains different from
global rest up to the overflow and eventually reaches the
fixed resting configuration. Determinism implies that all
states before the first visit to rest are distinct. Since
\(2^k\geq m+1\), the transient has length at least \(m\). Its last
\(m+1\) consecutive physical states form an exact countdown
of length \(m\), on \(O(k)\) vertices.

\section{Programmable periods for Exactly-Two}\label{sec:e2-periods}

Use present dual-rail data for a register containing a marker,
a lap counter \(j\) and parameters \(r,s\), initially \(j=0\).
The map increments \(j\bmod r\), preserves the other data,
chooses a long return when the old \(j<s\), and routes the
resulting word through exactly one of two paths.
For each rail, AND with the appropriate selector rail effects
the split, and OR effects the merger. The OR gates receive
an absent word on the unselected path. Even when the selected input
pulses, the receiving port of the absent input stays at rest.
Thus the merger sends no reciprocal pulse into the idle path.
Increment, equality and comparison can be computed by
parallel-prefix circuits \cite{KS1973,LF1980} of size
\(O(k\log(k+1))\) and depth \(O(\log(k+1))\);
use \(k+1\) bits for parameters when convenient.
The layouts are fixed before any values of the parameters
are chosen. Distribute common signals through duplicators,
and keep the register word aligned throughout. The dual-rail
implementation and padding increase size and depth by at
most a constant factor.

The available width-preserving delays in Appendix~\ref{app:e2}
allow the two total physical return durations to be
\(D,D+1\), \(D=O(\log(k+1))\). Choose \(D\) sufficiently
large compared with the fixed operation-window lengths.
Pad the return paths separately so that the shorter path reaches
the merger one physical step earlier than the longer path; all operations up to the
split have fixed offsets from the register emission, and the
operations after the merger have fixed offsets from the
next register emission. The unused branch remains at rest.
For each integer \(D^2\leq L\leq m\) write
\(L=rD+s\), \(0\leq s<D\leq r\).
The periodic schedule has successive register emissions at
\[
                     t_i=iD+\min(i,s),\quad 0\leq i\leq r .
\]
The register returns to its whole starting word at time \(L\).
Extend the schedule periodically to both directions of time.
At each individual module all successive operation windows
are disjoint, since emissions on each involved path are
separated by at least \(D\); the local histories therefore
compose by Lemma~\ref{lem:pulse-compose}.
The resulting full physical configuration is \(L\)-periodic.
It has least period \(L\), because the simultaneous pulses
on all negative rails of \(j\) at the designated register output
ports occur precisely when the emitted counter is zero,
at times in \(L\mathbb Z\).
This condition cannot occur between register emissions, since
each of these output ports changes from rest only on its
designated pulse. The remainder \(s\) is part of the register,
not the graph, so one graph supplies all long periods.

For shorter periods use the shift register of
Lemma~\ref{lem:shift} for each \(3\leq L<D^2\), restricting
to \(L\leq m\); a length-four shift supplies period two, and
a constant word gives period one. These cost \(O(D^4)\)
vertices in total. The same shift registers supply fixed bits.
Every unused module can be fixed. The clock therefore costs
$O(k\log(k+1)+D^4)$ vertices and does not depend on the desired
period.

\section{Programmable periods for Not-All-Equal}\label{sec:nae-periods}

For Not-All-Equal all four elementary pulse gates have
delay three. Directly using one sequence of pulses would
produce only periods divisible by three. We resolve this
by scheduling three disjoint trains of pulses on the same
circuit, not by using three copies of the circuit.

The register now includes an accumulator \(z\) in addition
to its marker, lap counter \(j\), and parameters \(r,s\).
Choose two return paths of logical lengths \(D,D+1\),
so their physical durations are \(3D,3(D+1)\), with
\(D\geq10\) and \(D=O(\log(k+1))\).
For a desired period \(10D^2\leq L\leq m\), let \(r\)
be the greatest integer at most \(L/D\) congruent to
one modulo three, and put \(s=L-rD\).
Then \(0\leq s<3D<r\).
Initially \(j=z=0\); update
\[
 j'=(j+1)\bmod r,\qquad
 e=\ind\{z+s\geq r\},\qquad z'=z+s-er.
\]
Return by the longer path exactly when \(e=1\).
A fixed collection of parallel-prefix addition, comparison
and subtraction circuits implements these operations in
size \(O(k\log(k+1))\), depth \(O(\log(k+1))\).
For example, addition uses the two-bit summary \((g,p)\)
for a block's carry function \(c\mapsto g\lor(p\land c)\);
two consecutive summaries combine as
\((g_H\lor(p_H\land g_J),p_H\land p_J)\).
Balanced recursive doubling \cite{KS1973,LF1980}
computes all prefixes. Subtraction is addition using
two's complement on a sufficiently wide word.
The values \(r,s,j,z\) and their intermediates fit in
\(k+1\) bits, and the width and layout depend only on \(m\).

For every integer \(i\), interpreted modulo the register
cycle as appropriate, the corresponding register counter
and accumulator are
\[
 j_i=i\bmod r,\quad z_i=is\bmod r,\quad
 t_i=3\big(iD+\lfloor is/r\rfloor\big)
     =3\lfloor iL/r\rfloor .
\]
The recurrence gives these identities and
\(t_{i+r}=t_i+3L\).
Prescribe this bi-infinite schedule and also its two
translations by \(L,2L\) on the same circuit.
For distinct pairs \((i,a),(i',a')\) with
\(a,a'\in\{0,1,2\}\), the difference
\((t_i+aL)-(t_{i'}+a'L)\) differs by less than three from
\[
                   [3(i-i')+(a-a')r]L/r .
\]
The bracket is a nonzero integer: reducing modulo three
and using \(r\equiv1\bmod3\) first forces \(a=a'\), then
\(i=i'\), if it were zero. Therefore the distance between
any distinct register emissions exceeds \(L/r-3\geq D-3\).
To illustrate the arithmetic of the schedule, take $D=10$,
$L=1001$, $r=100$ and $s=1$ (independently of the delay of a
particular circuit). The first few nonnegative emission
times from the three trains, including emissions inherited from
negative indices, are
\[
\begin{array}{c|rrrr}
a=0&0&30&60&90\\
a=1&8&38&68&98\\
a=2&19&49&79&109
\end{array}
\]
and the interleaving leaves room for every local gate to reset.
Although the individual trains repeat after $3003$ steps, the
combined schedule repeats after $1001$ steps.

The same separation estimate holds for the operations of any module
before the split or on one fixed return path, because their
times are obtained by fixed offsets from a subset of those
emissions. After the merger, use a fixed offset from the
next register emission; this also has the same separation.
There is ample separation for the five-step reset of
each primitive gate. In particular, even if the global
circuit contains several trains at once, they cannot
overlap within one module's operation window.
By Lemma~\ref{lem:pulse-compose} the full prescribed
history is a valid physical trajectory.

Translation by \(L\) permutes the three trains, since the
first train has period \(3L\). Thus the full trajectory has
period \(L\). The designated register output ports on the
negative rails of \(j\) pulse simultaneously exactly for
\(j=0\); among the three trains these events occur precisely
at the multiples of \(L\). Operation windows are separated,
so no simultaneous negative-rail pulse pattern can be made
by combining distinct emissions. Thus its least period is
exactly \(L\), irrespective of divisibility by three.

The remaining periods and invariant bits are provided by
the explicit small modules of Appendix~\ref{app:nae}.
They have total order \(O(D^4)\), including when
\(10D^2>m\). The total clock cost is again $O(k\log(k+1)+D^4)$ vertices.

\section{Assembly and space optimality}\label{sec:assembly}

\begin{proof}[Proof of Theorem~\ref{th:classification}]
The threshold exclusion and bit-complement conjugacy in
Section~\ref{sec:threshold} reduce the problem to the representatives
$E_1,E_2,N,P$ and XNOR. The Exactly-One pair is settled by
\cite[Theorem~1.2]{CDM2026EO}, and the affine pair by
Propositions~\ref{prop:affine-upper} and~\ref{prop:affine-lower}.

For either $E_2$ or $N$, take the disjoint union of $k$ fixed-bit
modules, $1+k$ countdown modules and the clock module. The
fixed bits have constant size; each countdown has $O(k)$ vertices
by Section~\ref{sec:other-count}. The clock costs
$O(k\log(k+1)+D^4)$, with $D=O(\log(k+1))$, so $D^4=o(k)$.
The total order is therefore $O(k^2)$.
Every factor, including the clock with its various parameter values,
is selected from one graph depending only on $m$.

For $E_2$, every connected component contains a permanent
$11$ edge (Appendix~\ref{app:e2} and Lemma~\ref{lem:shift});
Lemma~\ref{lem:permanent} joins the components at linear overhead.
For $N$, the support construction in Appendix~\ref{app:nae}
gives one simple connected cubic completion at linear overhead.
Both transformations preserve every transition of the specified
subsystem. Lemma~\ref{lem:product} now supplies exact embeddings
of all targets of order at most $m$, so $n_{E_2}(m),n_N(m)=O(k^2)$.
The unrestricted lower bound (Proposition~\ref{prop:lower})
gives the matching asymptotic order.

Importantly, the gate delays do not rescale the target dynamics.
The countdown factors consist of consecutive physical configurations,
and the clock factors have their prescribed \emph{physical} least
periods, rather than periods measured only at register emissions.
Consequently the product embedding satisfies
$F_{f,G}\circ\varphi=\varphi\circ T$ itself.

The eight tables with zero or one change are excluded, the six
tables with two changes are optimal, and the two tables with
three changes are universal but not optimal since their space
cost grows faster than any power of $\log m$.
\end{proof}

\section{Conclusions}

The number of changes in a four-bit weight-indexed truth table
completely determines whether a symmetric ternary Boolean rule
is exactly universal on simple connected cubic graphs.
It also characterizes those universal rules attaining the
optimal space order. Thus universality alone does not capture
the difference between the dynamical flexibility of nonlinear
and affine rules.

For each of the six rules with two changes,
$\liminf_{m\to\infty}n_f(m)/(\log m)^2>\tfrac12$
by~\cite[Theorem~10.3]{CDM2026EO}. For Exactly-Two and its dual,
the sharper bound in~\cite[Theorem~10.5]{CDM2026EO} gives a lower
limit of at least $0.522$. It remains to determine whether these
normalized costs converge and, if so, to compute their limits.

Two further questions remain particularly natural. The first is to
determine the precise asymptotic cost of a common affine host.
The lower bound uses the irreducible factors forced by the
required prime cycles, while the upper bound uses a separate
shift register for each maximal prime power. Closing the gap
requires a sharper understanding of the restrictions imposed by
cubic adjacency matrices on their linear dynamics.
The second is to seek a small, purely analytic pulse-gadget library
for Exactly-Two. The certified construction proves the optimal
asymptotic order, but its absolute constants are very large.
A smaller library would be of independent interest and could
make constructive comparisons between the six optimal local
rules meaningful at moderate target sizes.

\section*{Acknowledgments}

ChatGPT (OpenAI) was used to assist in exploring proof strategies,
refining and checking mathematical arguments, finding and checking
finite gadget certificates, implementing computational checks, and
preparing and revising the manuscript. The authors take full
responsibility for the correctness and integrity of the work.

\appendix

\section{Finite certificates for Exactly-Two pulse modules}\label{app:e2}

We specify the certificates and explain how their finite local
validity implies a family of arbitrarily large networks. The complete
integer tables are provided, as ancillary files of the arXiv version,
both in the machine-readable file \texttt{certificates.json} and in the
typeset supplement \texttt{certified\_gadgets.pdf}.
The following three programs verify the certificates:
\begin{itemize}
\item \texttt{verify\_certificates.py} reads the JSON file;
\item \texttt{verify\_certificates\_independent.py} reads the JSON file
  with independently written code, evaluating each trajectory label as
  a four-bit truth table over the input pairs;
\item \texttt{verify\_printed\_certificates.py} parses the supplement's
  source, confirms that it holds the same data as the JSON file,
  and checks the wiring plan described in Section~\ref{app:wiring}.
  Before running this verifier, use \mbox{\texttt{python3 make\_supplement.py}}
  to recreate \texttt{certified\_gadgets.tex} from the printed tables
  independently of the JSON file.
\end{itemize}
A fourth program, \texttt{verify\_NAE\_clock\_and\_cubic.py}, runs
finite cross-checks of the Not-All-Equal constructions; these are not
used in any proof. The four programs use only the Python standard
library. The certificate checks are exhaustive and the wiring plan
uses exact rational arithmetic. The file
\texttt{audit\_results.txt} records the programs' output. The statements below do
not depend on the search procedure that found these data.

\subsection{The trajectory representation}

For a module with two logical inputs \(x,y\), use the four symbols
\(x,y,X=x\oplus y,A=xy\) for Boolean functions of the inputs.
A trajectory is described by a string starting with its resting
bit followed by zero or more pairs consisting of a time and
a symbol. For example, \texttt{13x5X} specifies the resting
bit one, XORed with \(x\) at time three and with \(x\oplus y\)
at time five. At every unspecified time its value is the
resting bit. Unary modules use only symbol \(x\).

A star row \((a,b_1,\ldots,b_j,\tau;w)\) specifies \(w\)
vertices with trajectory \(a\), each demanding \(j\) internal
neighbours of the designated trajectories \(b_1,\ldots,b_j\).
All multiplicities \(w\) are positive integers.
If \(j=3\), the port tag \(\tau\) is empty.
If \(j=2\), the tag specifies one external neighbour.
Both endpoints of a port edge for Exactly-Two rest at one.
For an input tag \texttt{Ix1}, the external neighbour has
trajectory \texttt{10x} (a flip at time zero), and the
module's receiving vertex has trajectory \texttt{11x}.
More generally a tag \texttt{I}$\sigma t$ requires the
receiving vertex to flip by symbol \(\sigma\) at time \(t\),
and the external neighbour at time \(t-1\).
An output tag \texttt{O} specifies the output symbol
at time \(d\) at the sending vertex and the same flip at
time \(d+1\) at the external receiving vertex.
All output symbols and delays are given by
Table~\ref{tab:e2-certs}. A symbol equal to zero gives no flip.

\begin{table}[htbp]\centering\small
\begin{tabular}{llrrrr}\toprule
Module&Output&Delay \(d\)&Rows&Vertices (before lift)&Output ports\\\midrule
W5&\(x\)&5&36&532&18\\
B6&\(x\)&6&60&1840&136\\
S5&none&5&32&1096&0\\
X5&\(x\oplus y\)&5&162&389352&270\\
A6&\(xy\)&6&686&177927841280&467026560\\\bottomrule
\end{tabular}
\caption{Compressed Exactly-Two certificates. Multiplicities describe
finite graphs implicitly; the large A6 module is not materialized.}
\label{tab:e2-certs}
\end{table}

The input widths of W5, B6 and S5 are respectively 18, 68,
102 ports for \(x\) at external time zero. X5 requires
11700 ports for each of \(x,y\) at external time zero.
For A6 the required input widths are:
\[
\begin{array}{c|rrr}
\text{External time}&x&y&X=x\oplus y\\\hline
0&1556082144&1412370336&3826690560\\
2&3418414690&3059330430&8987000540
\end{array}
\]

\paragraph{Finite validity conditions}
For every star row and each of the four possible values of
\((x,y)\), check
\[
 a(t+1)=\ind\left\{\sum_{\text{three neighbours }b}b(t)=2\right\},
       \quad -1\leq t\leq d+2.
\]
Include the tag-prescribed external trajectory among the three
neighbours when applicable. All private trajectory corrections
occur between one and \(d+1\); outside the checked time range
both sides take their resting values. Check that the input and
output centre trajectories have exactly the required port
forms, and that port multiplicities agree with the specified
widths. Finally, for every pair of private trajectory labels
\(a,b\), let \(H(a,b)\) be the number of requested internal
incidences from vertices of type \(a\) to vertices of type
\(b\), counted with multiplicity. Check
\[
                  H(a,b)=H(b,a),\qquad H(a,a)\equiv0\pmod2 .
\]
These tests exhaust all assignments to the inputs and all
relevant local time indices. In particular, when \(x=y=0\),
every trajectory is resting and every local rule is satisfied.

For reproducibility, the verification procedure can be
summarized as follows:
\begin{enumerate}
\item Parse each label and confirm its times are distinct
positive integers in increasing order and at most \(d+1\).
Verify the degree, positive multiplicity, and unary-symbol
restrictions.
\item Accumulate the port and internal incidence counts,
and compare the centre label and the external port label
with the tag and output definitions.
\item For every row, four Boolean assignments and each time
in \([-1,d+2]\), evaluate all four trajectories and compare
the centre's next value to the Exactly-Two predicate.
\item Verify the port totals, balance and diagonal parity.
\end{enumerate}
These steps are implemented in each of the three certificate verifiers.
For W5, also verify the supplied explicit connected graph
with 532 vertices and 780 internal edges: its private
neighbour trajectory multisets are exactly the table
requirements, and it has 69 internal edges between
two vertices of trajectory \texttt{1} (permanently one).
The checks succeed using the supplied data. The printed-certificate
checker evaluates 38,120 Boolean identities across 976 rows, in
addition to the incidence, port and explicit graph checks.

\subsection{Realizing the balanced incidence tables}

\begin{lemma}[From trajectory stars to a simple module]\label{lem:stars}
A certificate satisfying the finite validity and balance
conditions above has a finite undirected realization with
the specified external port histories. A simple realization
exists with eight times as many private vertices and ports,
with the same ratio of input to output widths.
\end{lemma}
\begin{proof}
Create one labelled vertex for each occurrence of a row,
with internal stubs for each of its neighbour requests.
For two distinct trajectory labels, match the \(a\)-to-\(b\)
stubs bijectively to the \(b\)-to-\(a\) stubs; for each
single label pair its stubs, possible by diagonal parity.
This gives a multigraph with the prescribed internal
neighbour multiset (counting loops twice) and the prescribed
external stubs. The local equations of every row are therefore
satisfied for each input assignment and each time.

To remove loops and parallel edges, take eight indexed
copies of every vertex, with indices in \(\mathbb Z/8\mathbb Z\).
For a pair of distinct old vertices \(u<v\), replace its
\(j\)-th parallel edge, \(j=0,1,\ldots\), by edges
\(u_i v_{i+j}\) for all \(i\).
There are at most three such edges. For a loop at a vertex,
use the cycle of its eight copies, giving two distinct
neighbours at each copy. There is at most one loop at any
vertex because the total degree is at most three.
Replicate every external stub in each copy.
No loops or parallel edges remain, and each copy sees the
same multiset of trajectory labels as the corresponding
old vertex. Thus all the verified local histories are
unchanged. Components with no external stubs may be omitted:
they have no effect on any interface.
\end{proof}

We use the explicit connected realization of W5 rather
than lifting it. For the other certificates, taking the
lift multiplies input and output widths by the same
integer factor, so all ratios are preserved. In particular
the pulse copy W5 has gain one and delay five; B6 doubles
the number of output ports relative to input ports and
has delay six. S5 absorbs pulses without producing any
output port.

\subsection{Assembling bounded-width logical ports}\label{app:wiring}

Here width means the number of simultaneous identical port
pulses in a bundle, not a new local state or alphabet symbol.
We describe the wiring first in rational width units; because
only finitely many constant-size macro gates are used,
one common integer scaling suffices to realize all their
port multiplicities by disjoint copies.

A copy W5 preserves width. An array of B6 copies with
one bundle as input gives twice that width as output.
Partition the resulting output ports into desired bundles;
divide them further by additional duplicators as needed.
Unused ports go to S5 arrays. For any fixed list of rational
positive desired widths, sufficiently many doublings yield
at least their sum; partition the bundle and send the excess
to S5, omitting a zero excess. The number of doublings is
a constant for that fixed list. Copies of W5 placed at the
connections ensure that every inter-module port is joined
to a complementary-direction port with the same rest bit
and required flip history, including its reciprocal pulse.
Each such copy path has known physical delay.

There are two convenient width-preserving delays. The first
is W5, of delay five. The second is B6 followed on one half
of its output by W5, with the other half sent through W5
to S5. It has delay eleven and the original width. Therefore
a width-preserving delay of any sufficiently large integer
length is available, by the coprimality of five and eleven
(e.g.\ every integer at least 40 is a nonnegative combination
of these delays). These paths provide both arbitrary fixed
alignment and consecutive return durations.

For X5 of unit output width the input width for each operand
is \(11700/270=130/3\), supplied by the duplication procedure.
For A6 of unit output width, first form \(X=x\oplus y\)
using X5, retaining adequate copies of \(x,y\). Produce
the six desired bundles of \(x,y,X\), each with width equal
to the corresponding input count divided by \(467026560\).
Using width-preserving delays, align the first three bundles
to the same sufficiently late time and the other three to
that time plus two. This precisely supplies the two input
times of A6. It gives AND at some fixed finite delay;
OR is obtained as \((x\oplus y)\oplus(xy)\).
A fan-out-two gate can duplicate a bundle to two equal
output bundles. To terminate a logical wire, use an array of S5
copies preceded by W5, of unit external width. Include this
termination operation in the finite set of macros to be scaled. Every logical macro gate consists of a
fixed finite collection of primitives, beginning with
matched inputs and ending with W5 on each output;
S5 handles every surplus pulse. We can pad all ordinary
macro outputs to one common constant delay, using the
five- and eleven-step width-preserving paths.

To make this description integral, choose the external
logical bundle width \(W\) to be a sufficiently large
common multiple of the denominators of every rational
primitive multiplicity occurring in these finitely many
macros (including the lift factor where relevant).
Each primitive copy count is then a nonnegative integer,
and port counts match exactly. Joining distinct copies
by bijections of equal-size port bundles is simple:
each port is one vertex with exactly one external stub.
It also fills all degrees. Circuits can be built with
exactly this fixed external width for every logical
edge; no factor in \(W\) depends on \(k\) or \(m\).
For reference, \texttt{verify\_printed\_certificates.py} constructs
an explicit rational wiring plan for these macros and obtains the common integer width
$W=3\,429\,843\,056\,640$ and ordinary macro delay $389$.
These particular constants are not needed for the argument.

By the local certificate and Lemma~\ref{lem:pulse-compose},
these operations implement the stated pulse truth tables
even after the undirected port edges are added.
The maximum operation-window length of a macro is a fixed
constant. Padding between uses as in the main construction
ensures disjoint windows; alternatively each primitive may
be checked on its own schedule. Modes with no pulse have
the resting history.

Every remaining component containing any non-W5 primitive
has a port connected via W5 (port-free components were
discarded), and W5 is connected. Thus each connected
component of the assembled pulse network contains a full
W5 copy with a permanent \(11\) edge.
Such an edge is internal, not a port connection.
Use Lemma~\ref{lem:permanent} to join these components
and the shift-register components without affecting any
encoded history. This verifies the structural assumption
required in the Exactly-Two part of the classification.

The certificates have large absolute constants, notably
A6. Their role is a finite exact existence proof and
not a practical implementation of those large graphs.
Obtaining a small analytic gadget library for Exactly-Two
would be a valuable independent simplification.

\section{Small pulse gadgets for Not-All-Equal}\label{app:nae}

Here a sending port rests at zero and a receiving port at
one. The other unfilled incidences of a private vertex
are interpreted as neighbours with state one, to be provided
by a permanent support construction below.

\subsection{Four primitive modules}

Number the vertices starting from zero, list the input ports
first and the output ports next. Each needs one external
connection. An edge written \(ij\) connects vertices \(i,j\).
The finite graph and resting word in each row of
Table~\ref{tab:nae-gates} completely define the module.

\begin{table}[htbp]\centering
\begin{tabular}{lcccl}\toprule
Operation&Inputs&Outputs&Resting word&Internal edges\\\midrule
Copy&1&1&101101&02 12 13 24 34 45\\
Duplicate&1&2&10011&03 13 14 23 24\\
AND&2&1&11011&03 13 23 24\\
OR&2&1&1101101&03 14 23 24 35 45 56\\\bottomrule
\end{tabular}
\caption{Not-All-Equal pulse modules; missing nonport incidences
read permanent ones.}\label{tab:nae-gates}
\end{table}

The following finite test proves their interfaces. Feed the
logical input bits as pulses at time zero. Every receiving
port flips once, at time one, precisely for an active
input bit. Every output port flips once, at time three,
precisely for the gate output bit. Feed back that output
pulse by changing the adjacent external receiving port at
time four. At time five all private states have returned
to rest. If no input bit is active, all private states stay
at rest. For example, the AND module with inputs \((1,1)\)
has private words at times one through five
\[
   00011,\quad11001,\quad11111,\quad11000,\quad11011.
\]
With one active input, only its receiver flips at time one
and all states are resting again at time two.
Table~\ref{tab:nae-histories} gives the nontrivial cases.
For zero inputs, the resting word is unchanged. Each row is
obtained by applying $N=1$ precisely at neighbourhood weights
one or two, including the prescribed external input at time
zero and the returned output at time four. An unused output port can be connected to a new receiving vertex
with two permanent-one neighbours: its state changes from one to zero
exactly one step after the output pulse, and returns to one the next
step. This provides the prescribed reciprocal pulse without an
additional output.
For each vertex, the update includes all specified
external and fixed-support neighbours. Since the cases
cover every assignment and time through return to rest,
Lemma~\ref{lem:pulse-compose} applies to any compatible
wiring and nonoverlapping schedule.

\begin{table}[htbp]\centering\small
\begin{tabular}{@{}llccccc@{}}
\toprule
Module & Inputs &$t=1$&$2$&$3$&$4$&$5$\\
\midrule
Copy & 1 &001101&100101&111111&100000&101101\\
Duplicate &1 &00011&10001&11111&10000&10011\\
AND &01&10011&11011&11011&11011&11011\\
&10&01011&11011&11011&11011&11011\\
&11&00011&11001&11111&11000&11011\\
OR &01&1001101&1101001&1111111&1100000&1101101\\
&10&0101101&1100101&1111111&1100000&1101101\\
&11&0001101&1100001&1111111&1100000&1101101\\
\bottomrule
\end{tabular}
\caption{All nonzero-input histories of the Not-All-Equal modules.
Time zero is the resting word of Table~\ref{tab:nae-gates}.
The last column is again the resting word.}
\label{tab:nae-histories}
\end{table}

\subsection{Short periods and invariant bits}

One edge with all remaining incidences reading one maps
\((x,y)\) to \((1-y,1-x)\). The two fixed states
\(01\) and \(10\) encode one invariant bit. The other two states
form the cycle \(00\leftrightarrow11\).
The following small modules supply periods three and four;
missing incidences again read one. The state integer is
\(\sum_i2^i x_i\).
\[
\begin{array}{c|l|l|c}
L&\text{Internal edges}&\text{Orbit in temporal order}&\text{Fixed state}\\\hline
3 &01\ 02\ 12\ 13\ 23&0,9,15&6\\
4 &01\ 12\ 13\ 24\ 25\ 34\ 35\ 46\ 56&0,65,115,50&61
\end{array}
\]
Direct substitution establishes the listed cyclic transitions and fixed states; the displayed orbit configurations are pairwise distinct.
For any \(L\geq5\) assemble \(L\) copy modules in a ring,
joining the output of one to the input of the next.
Prescribe an incoming pulse to copy \(i\) at exactly the
times \(t\equiv3i\pmod L\).
Its output occurs three steps later and agrees with the
input schedule of the next copy, including the last-to-first
edge. Successive events at each copy are separated by at
least five steps, so their local histories compose.
The trajectory has period \(L\); one specified output port
flips exactly once in each \(L\) steps, excluding a smaller
period. The resting state is fixed and is used when the
module is inactive. This requires \(O(L)\) vertices.

\subsection{A connected cubic support construction}

After all intended pulse-port connections have been made,
each connected component of the core contains a vertex
with at least one unfilled incidence: this holds in every
primitive of Table~\ref{tab:nae-gates}, as well as in all
short-period and edge modules. The core has maximum degree
three and uses the update with the missing inputs equal to one.

Take six disjoint copies of the entire core. For every
unfilled incidence in each copy, introduce its own new
support vertex, joined to the original vertex and
prescribed state one. Group all support vertices into
triples, and introduce one centre adjacent to each of
the three supports of its triple, prescribed state zero.
The number of supports is a positive multiple of six,
so there is a positive even number of triples.
In each triple select two distinct supports \(p_i,q_i\)
and use a matching of edges \(q_ip_{i+1}\) with cyclic
indices. Pair the remaining one support per triple
arbitrarily. Each support has received exactly one
support neighbour, hence all vertices have degree three.
Every support sees a centre zero and a partner one,
so it has weight one or two independently of its data
neighbour and stays one under Not-All-Equal.
Every centre sees three ones and stays zero.
The copied original vertices thereby receive precisely
their assumed permanent ones.
The support-centre blocks are connected by the cyclic
matching, and every old component has a support, so
the entire graph is connected. Vertices of different
types and copies are distinct and the matchings have
disjoint endpoints, making the graph simple.
Its order is linear in that of the core; duplicating
the old configuration into six copies and adjoining the
support and centre constants is injective and preserves
the entire core's configured dynamics in one step.
This completes the proof of the required support realization.

\bibliographystyle{plain}
\bibliography{bib}
\end{document}